# Fingertip Contact Locations during Pickup of Spheres with Different Diameters

Michiru Sobue, *Member, IEEE*, Izumi Mizoguchi, *Member, IEEE*, and Hiroyuki Kajimoto, *Member, IEEE*

***Abstract*— Tactile acuity varies across the human fingertip, generally increasing from the proximal finger pad toward the distal tip. Whether this spatial distribution corresponds to fingertip use during object manipulation remains unclear. We examined this relationship by measuring fingertip contact locations as participants picked up stainless-steel spheres of varying diameters from a flat surface. Contact locations were recorded using rubber-band reference markings along the curved fingertip surface and expressed in normalized surface coordinates. Contact locations shifted systematically toward the distal tip for smaller spheres and toward the proximal finger pad for larger spheres. Lateral asymmetries were also observed, including a consistent bias toward the outer side of the thumb relative to the operational local reference center. These patterns were qualitatively consistent with previously reported tactile acuity distributions, indicating a qualitative spatial correspondence between contact behavior and fingertip sensory organization. The findings also provide task-specific guidance for tactile interface coverage: prioritize distal regions for small-object pickup, extend coverage toward the proximal pad for larger objects, and include the outer lateral surface of the thumb.**

## I. INTRODUCTION

HUMAN tactile perception is tightly coupled with action. During object manipulation, the hand does not interact with objects uniformly; instead, different fingertip regions are recruited depending on the task and object geometry. This suggests that the spatial organization of tactile sensitivity across the fingertip may be related to how the fingertip is naturally used during manipulation.

Human fingertips exhibit exceptionally high tactile acuity, enabling fine object manipulation and surface exploration. Psychophysical studies have traditionally characterized tactile acuity using measures such as two-point discrimination thresholds and grating orientation tasks [1][2]. Here, "tactile acuity" refers strictly to spatial discrimination capability. However, tactile acuity is not spatially uniform even within a single fingertip. The seminal work of Johansson et al. [3] demonstrated that the distal hemispherical region exhibits higher acuity than the flatter pad region. Mechanistically, these regions of high spatial acuity coincide with high densities of fast adapting type I (FA I) and slowly adapting type I (SA I) mechanoreceptors [3]. SA I afferents detect sustained pressure and local spatial features such as edges, whereas FA I afferents specialize in dynamic contact events and micro-slips. These dynamic responses are relevant to object manipulation. Afzal et al. [4] showed that perceiving small lateral displacements of 0.2–0.5 mm helps humans assess surface friction and slipperiness. Static spatial discrimination thresholds do not directly quantify sensitivity to such transient lateral slips. Accordingly, the previously measured tactile acuity map is used in the present study as a spatial reference for comparison with contact locations, rather than as a validated proxy for dynamic slip detection or mechanical filtering.

More recently, Sobue et al. [5] quantitatively reported that tactile acuity gradually declined from the fingertip end toward the DIP joint of the finger, and that the lateral sides of the finger show only about half the acuity of the flat pad region (Fig. 1). Furthermore, they observed that in the thumb, tactile acuity tends to be higher on the outer side than on the inner side.

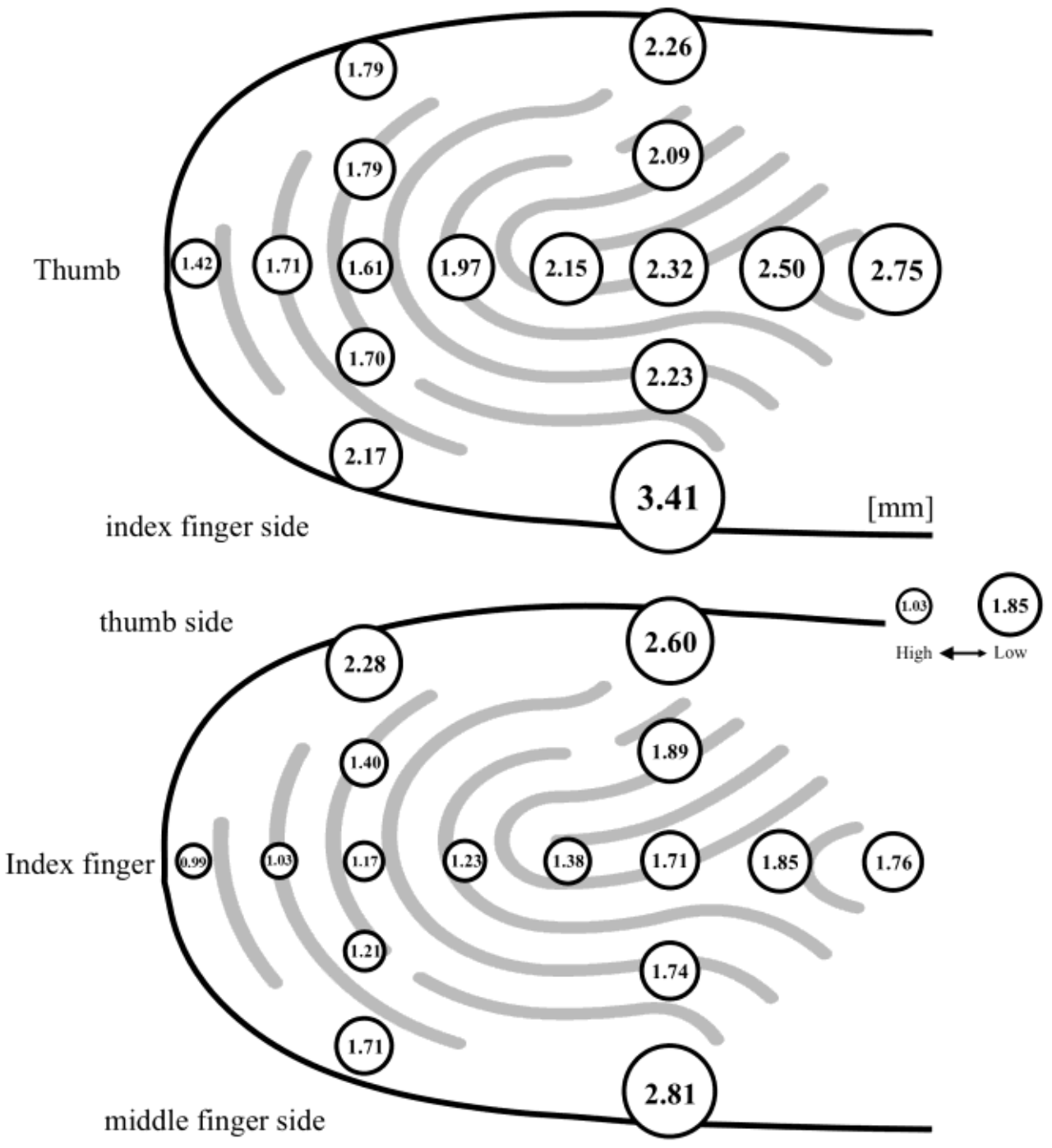

**Fig. 1.** Distribution of tactile acuity for the thumb (top) and the index finger (bottom). The numerical values in the figure indicate tactile acuity expressed as spatial discrimination thresholds in millimeters (mm). (Reconstructed from [5])

This work was supported by JST A-STEP Grant Number JPMJTR23RC and JSPS KAKENHI Grant Number 26H02526.

M. Sobue, I. Mizoguchi and H. Kajimoto are with The University of Electro-Communications, 1-5-1, Chofugaoka, Chofu, Japan, Tokyo (email: {sobue, mizoguchi, kajimoto}@kaji-lab.jp)

This study is approved by the ethical committee of The University of Electro-Communications (H25022)

This lateral asymmetry in the thumb is particularly revealing: while conventional models assume uniform usage of the thumb pad during opposition, a local concentration of acuity on the outer edge implies functional specialization tailored to specific orientation-dependent manipulation tasks.

Despite these findings, the behavioral or evolutionary significance of such a non-uniform tactile acuity distribution remains unclear. One possible explanation is that tactile acuity simply reflects how frequently different fingertip regions are used during daily activities. However, this explanation alone cannot account for previously reported observations that some relatively infrequently used regions also exhibit high tactile acuity. An alternative hypothesis is that tactile acuity reflects task-specific functional demands imposed by natural object manipulation rather than overall usage frequency. If the distal end of the fingertip consistently exhibits higher tactile acuity, it is reasonable to assume that this sensory specialization provides an advantage during ecologically relevant manual tasks.

Picking up an object from a flat surface is one of the most fundamental precision manipulation behaviors performed by humans. Because the available contact location is strongly constrained by object geometry, this task provides an appropriate model for investigating whether natural contact strategies correspond to the spatial distribution of tactile acuity. During such tasks, contact locations may vary across object-diameter conditions due to differences in geometric clearance and mechanical demands. Smaller spheres may favor contact near the distal fingertip, whereas larger spheres may allow contact with broader pad regions. If these contact strategies systematically correspond to tactile acuity distribution, this would indicate a qualitative spatial correspondence between contact behavior and fingertip sensory organization under the tested pickup conditions. The purpose of the present study is not to distinguish biomechanical constraints from sensory specialization, but rather to determine whether behavioral contact locations correspond to the previously reported tactile acuity map.

To investigate this possibility, accurate measurement of fingertip contact locations during pickup is required. Our previous study [6] explored this relationship using cylindrical objects and front-view imaging of ink-stained fingertips. While the results suggested size-dependent contact strategies, the method had two important limitations. First, its localization accuracy was limited because the contact positions were estimated from two-dimensional frontal images. Consequently, contact position changes occurring on the curved distal fingertip surface were underestimated, particularly near the fingertip end and lateral regions where perspective distortion was greatest. Second, cylindrical objects produce elongated line contacts, reducing spatial localization precision.

To address these limitations, the present study employed spherical objects instead of cylinders to produce more spatially localized contact regions. We also introduced a normalized coordinate system using elastic reference markings placed along the curved fingertip surface, rather than relying solely on frontal image projection. This approach enabled contact positions to be recorded across distal, pad, and lateral regions and used to characterize size-dependent changes in pickup contact location.

By clarifying how fingertip contact strategies vary with object size, this study examines whether natural object pickup behavior corresponds to previously reported tactile acuity distributions. Beyond its biological implications, understanding region-specific fingertip usage may also provide practical design guidelines for tactile interfaces. For example, when only a limited number of tactile actuators or tactile sensors can be implemented, the present findings suggest that sensing or stimulation resources should preferentially be allocated to fingertip regions that are naturally recruited during object manipulation rather than being distributed uniformly across the entire fingertip. The immediate engineering relevance concerns region-aware sensing and stimulation interfaces for small-object precision manipulation, including wearable VR/AR and teleoperation systems. Application to industrial or medical teleoperation involving higher forces, different object properties, or additional safety constraints requires separate validation under the relevant task conditions.

## II. RELATED WORK

### *A. Functional use of fingertips in manipulation*

A substantial body of work has examined how different fingers and fingertip regions contribute to object manipulation. Studies of grasping behavior in daily life have consistently shown that the thumb, index finger, and middle finger play dominant roles in dexterous interactions, particularly during precision grasping tasks [7][8]. Recent investigations using sensorized data gloves have further characterized reach-to-grasp kinematics and synergistic control patterns across digits [9][10]. The thumb has been reported to participate in nearly all grasping actions, with the index finger serving as a key counterpart in fine object handling [8]. In addition to the central finger pad, the lateral surfaces of the fingers also contribute to specific grasping strategies, such as lateral pinch configurations, highlighting that object interaction relies on multiple distinct fingertip regions rather than a single uniform contact surface [11].

These findings suggest that tactile demands differ substantially across fingertip regions depending on the manipulation strategy. However, while broad daily usage statistics describe general hand postures, picking up small objects from a flat surface represents a highly constrained interaction governed by local mechanical limits. Quantitative evidence regarding how contact locations within the fingertip change according to object sizes in such specific tasks remains limited.

### *B. Biological basis of tactile acuity distribution*

The human fingertip exhibits exceptionally high tactile acuity compared with other hand regions, supported by a dense distribution of mechanoreceptors and peripheral innervation [12], [13]. In particular, FA I and SA I afferents, which contribute to spatial tactile perception through responses to skin deformation and sustained pressure, are concentrated at the distal end of the fingertip. Recent psychophysical studies have further demonstrated that humans can detect submillimeter lateral skin displacement during the initial contact phase of object manipulation, which plays a critical role in friction perception and the prevention of object slip [4]. Furthermore, natural reaching movements generate small lateral slips at initial contact, suggesting that high tactile resolution is required during the earliest stage of grasp formation rather than only during static holding [14].

Such non-uniform allocation of sensory resources has often been discussed in relation to efficient coding theory [15], which proposes that neural resources are preferentially allocated to behaviorally important sensory inputs. This framework offers a plausible explanation for why the fingertip generally exhibits higher sensitivity than less frequently used hand regions.

Although tactile spatial acuity can improve through perceptual learning, such improvement is subject to physiological constraints. Spatial patterns imposed on the skin are mechanically transformed before reaching the receptors [16], and the resulting neural representation is constrained by the density and receptive-field properties of peripheral mechanoreceptive afferents [3]. Consistent with these constraints, tactile spatial acuity has been shown to improve with training toward a limit associated with finger size [17]. Thus, regional tactile acuity is likely shaped by constraints acting across multiple stages, including skin mechanics, peripheral spatial sampling, and subsequent neural processing, rather than by use-dependent learning alone.

Neither general usage frequency nor these physiological constraints alone explains the fine-scale variation in tactile acuity within the fingertip. Previous psychophysical studies have shown that tactile acuity changes systematically even within a single fingertip, gradually increasing toward the distal tip and varying across lateral regions [5]. Moreover, these spatial differences do not always correspond directly to gross usage frequency. For example, although the thumb-side lateral surface of the index finger is frequently used in lateral pinch configurations [11], higher tactile acuity has been reported on the opposite lateral side near the fingertip end [5]. A recent systematic review found no consistent evidence for a general tactile-acuity advantage of the right or left hand [18]. However, to our knowledge, no previous study has determined whether fine-scale within-fingertip lateral asymmetries, such as the thumb-side versus middle-finger-side difference, are preserved or reversed according to handedness. Our previous study [5] was the first to map tactile acuity at this spatial resolution across the lateral and longitudinal regions of both fingertips, but it did not systematically compare the two hands. These observations suggest that coarse usage frequency alone may not fully explain the fine spatial organization of tactile acuity. Other factors, including task-specific functional demands, developmental adaptation, and efficient neural coding, may also contribute to the observed sensory organization.

## *C. Measurement of fingertip contact during manipulation*

Understanding the functional significance of tactile acuity distribution requires accurate measurement of where contact occurs on the fingertip during natural object interactions. However, precise localization of fingertip contact remains technically challenging due to fingertip deformation, curved geometry, and dynamically changing contact conditions.

Several approaches have been proposed to analyze finger usage during manipulation. Motion capture systems with reflective markers have been widely used in robotics and biomechanics to estimate finger posture and joint mechanics [19], but they do not directly provide high-resolution information about skin-level contact location. Glove-based tactile sensing systems [20], [21] offer dense contact measurements but introduce an additional material layer between the skin and the object. This is particularly problematic in the present task, which requires the distal fingertip to approach and lift spheres ranging from 1.0 to 7.0 mm in diameter from a flat supporting surface. Even a thin glove layer can alter substrate clearance, the first point of contact, local skin deformation, and the ability of the fingertip or nail to approach the object. For example, the elastic sensor glove reported in [21] has a thickness of approximately 0.2 mm in regions without sensors or conductors and approximately 0.4 mm in active sensing regions. We therefore used a bare-finger measurement method to avoid introducing an artificial layer at the skin–object interface.

Alternative non-occluding approaches have been explored, including fingernail deformation sensing [22], color-pattern analysis [23], and tactile event recognition using fingernail-mounted sensors [24]. These methods are effective for estimating force magnitude, contact occurrence, or approximate interaction states, but were not designed for precise localization of contact positions across the fingertip surface.

Other methods estimate contact from the object side, such as thermal transfer analysis [25], but these approaches reveal where the object was touched rather than which fingertip region was involved. High-precision magnetic motion tracking [26] combined with 3D fingertip models could, in principle, estimate contact positions, yet accurately accounting for soft tissue deformation remains difficult.

Detailed optical analyses of fingertip deformation using transparent interfaces have also been reported [27], though these methods are primarily suited for controlled sliding interactions rather than bare-hand pickup tasks, because the object itself occludes the contact zone during grasping.

Furthermore, while finite element modeling (FEM) can simulate tissue deformation under load, accurately modeling unconstrained, real-time bare-skin interactions across varied finger geometries remains computationally challenging.

Taken together, these methods provide valuable information about manipulation mechanics and contact events, but precise localization across the curved fingertip surface remains challenging during unconstrained bare-finger pickup.

### *D. Relevance to haptic interface design*

Understanding how different fingertip regions are naturally engaged during object interaction also has implications for tactile interface design. Although high-density tactile displays have been developed [28]-[30], empirical guidance regarding which fingertip regions should be prioritized for stimulation remains limited. Prior work has optimized stimulation layouts based on tactile acuity distribution [31], and recent studies have highlighted the sensing capabilities of lateral fingertip regions [32]. The force sensitivity examined in [32] and the spatial discrimination thresholds reported in [5] characterize different perceptual dimensions. These findings provide complementary design constraints: force sensitivity informs the detectable stimulus magnitude, whereas spatial acuity informs the useful spatial arrangement of sensing or stimulation elements. A region with high force sensitivity does not necessarily exhibit superior spatial acuity. Beyond spatial acuity alone, factors such as local skin thickness, compliance, and force sensitivity should also inform region-aware haptic presentation. On the other hand, direct behavioral evidence linking object interaction strategies to region-specific fingertip usage remains scarce.

The present study addresses this gap by directly measuring fingertip contact locations during natural bare-hand pickup tasks using a normalized surface-coordinate method designed for curved fingertip geometry. By clarifying how contact strategies vary with object size, this work provides evidence that may help explain the functional significance of non-uniform tactile acuity distribution and inform the design of region-aware tactile interfaces.

## III. EXPERIMENT

### *A. Experimental setup*

We used stainless-steel spheres coated with black ink. Commercial stamp ink was used for the coating. The ink was applied sparingly to avoid visible pooling or excessive accumulation on the sphere surface. The experimenter visually checked the coating before each pickup trial. Ink-film thickness and wetness were not quantitatively measured; therefore, small variations across trials could not be completely excluded. The stainless-steel spheres had six different diameters: 1.0, 1.5, 2.0, 3.0, 5.0, and 7.0 mm (Fig. 2). Their masses were 0.004 g, 0.014 g, 0.033 g, 0.112 g, 0.515 g, and 1.423 g, respectively, in order of increasing diameter. To reduce slippage caused by the ink coating, each sphere was manually abraded using #240 sandpaper. Abrasion was continued while visually inspecting the surface until no visibly glossy or unabraded regions remained. The abrasion force, number of strokes, and resulting surface roughness were not quantitatively measured; therefore, identical surface roughness across sphere diameters was not experimentally established.

When participants picked up these spheres placed on a flat surface, ink was transferred onto their fingertips, allowing the contact locations to be measured. To record contact positions on the curved fingertip surface in a normalized manner across participants with different finger sizes, a rubber band marked with evenly spaced reference points was used (Fig. 3).

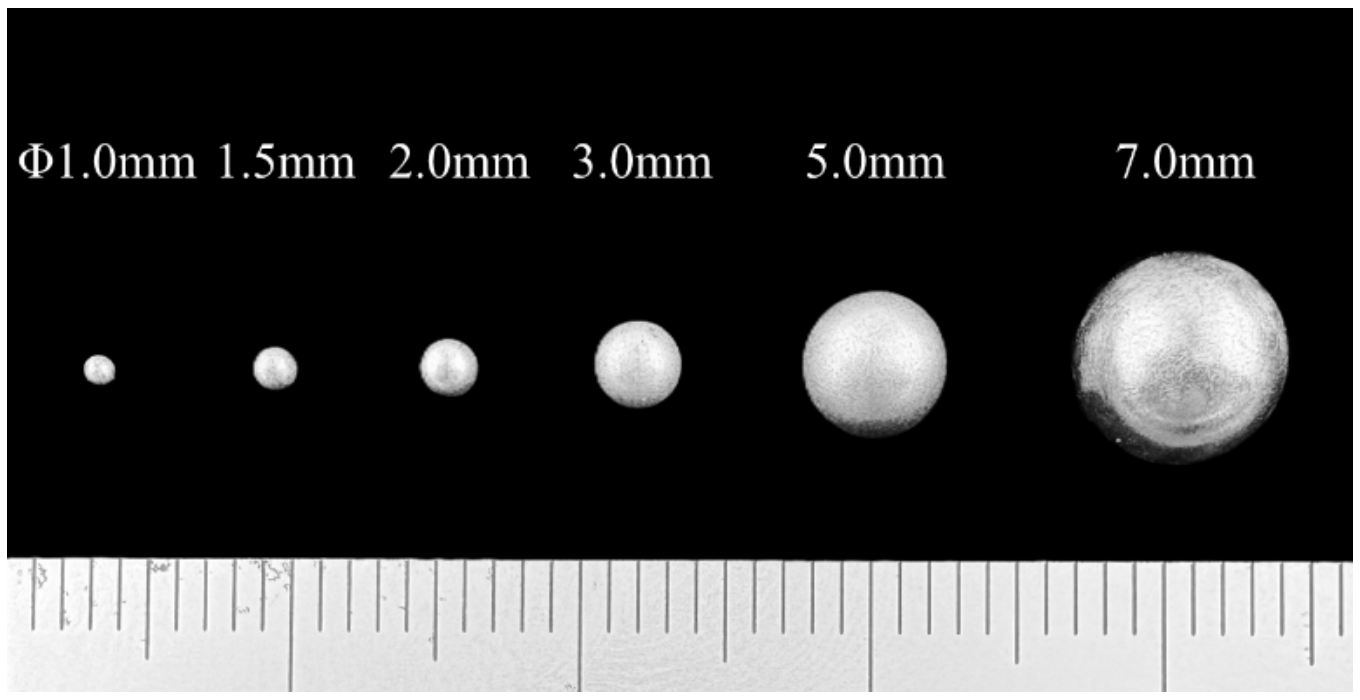

**Fig. 2.** Stainless-steel spheres (from left: 1.0, 1.5, 2.0, 3.0, 5.0, and 7.0 mm in diameter).

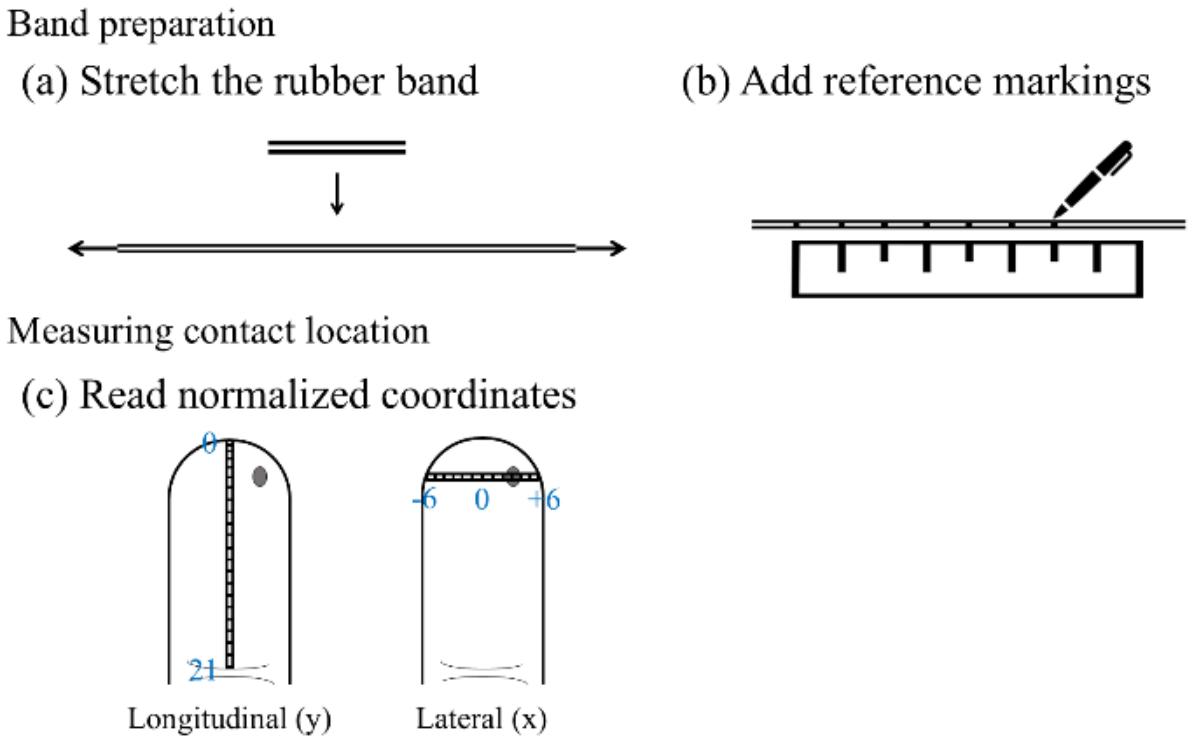

**Fig. 3.** Procedure for preparing the rubber bands and measuring normalized contact coordinates. (a) Stretching the rubber band to the prescribed length. (b) Adding equally spaced reference markings using a ruler. (c) Measuring the longitudinal ($y$) and lateral ($x$) coordinates of the ink mark on the curved fingertip surface using separately marked rubber bands. The longitudinal measurement span ranges from 0 to 21, whereas the lateral measurement span ranges from −6 to +6, with the central reference mark defining $x = 0$.

### *B. Procedure*

The experiment was conducted with the approval of the ethics committee of the University of Electro-Communications (No. H25022).

Sixteen participants (10 males and 6 females; age range: 19–24 years; mean age: 20.9 years; 15 right-handed) took part in the experiment. The sample size was not determined by an a priori power analysis. A cohort of 16 participants is comparable in scale to many fingertip psychophysical studies, although cohort sizes in the literature vary and some studies have included larger or smaller samples. None of the participants wore artificial nails or had excessively long nails, which were defined as nails extending 2 mm or more beyond the fingertip contour when viewed from the palmar side. Although nail length could potentially influence grasping behavior, the experimenter visually confirmed during each trial that participants did not use their fingernails to grasp or lift the spheres. The length of the index finger (from the DIP joint to the end of the fingertip) ranged from 26.0 to 34.0 mm (mean: 30.6 mm), and the width (at the widest point) ranged from 19.0 to 29.0 mm (mean: 24.6 mm). For the thumb, the length ranged from 32.0 to 44.0 mm (mean: 38.2 mm), and the width ranged from 24.0 to 37.0 mm (mean: 29.5 mm). All measurements of length and width were taken along the curved surface of the skin.

Before the main experiment, the participants practiced picking up spheres of each size. They were instructed to (i) grasp the sphere near its center, (ii) complete the pickup in a single attempt, and (iii) release the sphere immediately after lifting without rolling it between the fingers to minimize ink smearing and secondary contact caused by rolling or repositioning of the sphere after pickup. Compliance with these instructions was visually confirmed by the experimenter during each trial.

Before each session, their fingers were cleaned with ethanol to reduce the influence of perspiration. They then picked up a stainless-steel sphere coated with black ink, placed on a flat table surface, using their right hand (Fig. 4), and immediately released it. The supporting surface was a flat melamine-faced board and was the same across all trials. Its frictional properties and compliance were not quantitatively measured. Afterward, contact locations were measured using the marked rubber bands (Fig. 3). Following the measurement, any ink remaining on the fingertips was thoroughly removed using ethanol and soap. This procedure was defined as one trial, and it was repeated five times for each condition, resulting in a total of 30 trials per participant. The order of sphere-diameter conditions was randomized separately for each participant. Rest periods were provided when requested or when visible skin irritation was observed, but their durations were not systematically recorded. Skin hydration was not measured; therefore, restoration of baseline skin hydration between trials was not verified.

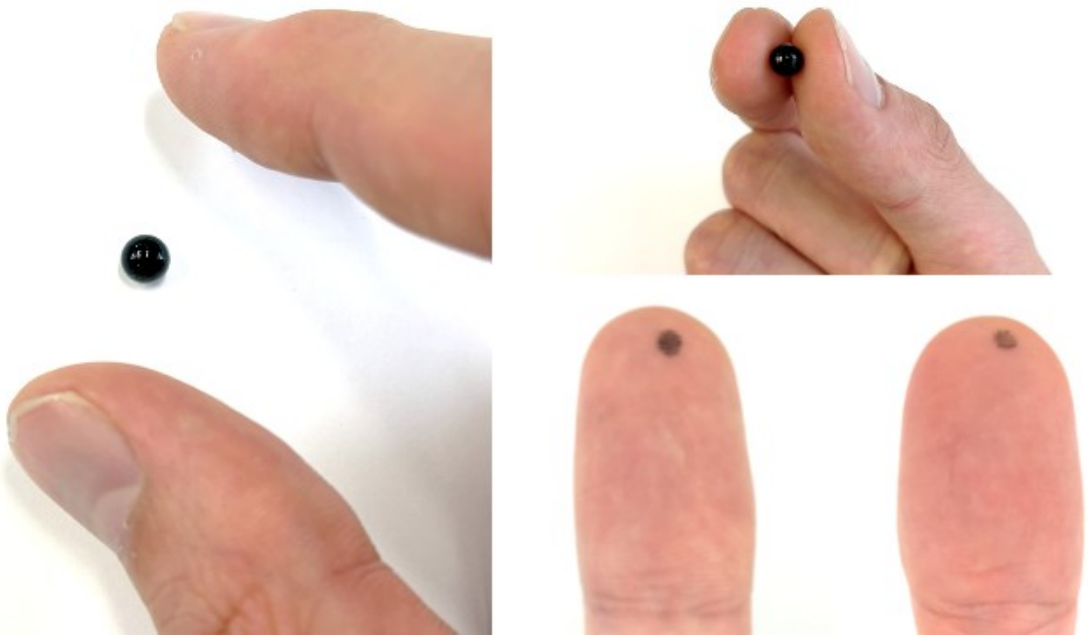

**Fig. 4.** Picking up a stainless-steel sphere with black ink on its surface, and ink stains on fingertips (left: index finger, right: thumb).

## *C. Measurement of contact location*

Because finger size varied across participants, contact locations were recorded using a normalized coordinate system based on each participant’s finger dimensions, enabling consistent comparison across individuals. Specifically, a stretchable rubber band with equally spaced markings was placed along the curved finger surface between distal and proximal reference points. The distal reference point was operationally defined as the single point on the fingertip skin contour that was located farthest distally along the longitudinal direction of the digit. This point corresponded to the location on the fingertip contour where the skin extending from beneath the distal free edge of the nail curved toward the volar fingertip surface. The proximal boundary was defined using the most distal flexion crease associated with the distal interphalangeal (DIP) joint for the index finger and the interphalangeal (IP) joint for the thumb. When multiple flexion creases were visible, the crease located farthest distally was selected. When the selected crease had a visible width, its most distal edge was used as the joint boundary. The proximal reference point was defined as the intersection between this distal edge and the longitudinal path traced by the rubber band. The rubber band was manually placed along the curved finger surface so that its distal and proximal endpoint marks coincided with the distal and proximal reference points, respectively. The surface path traced by the rubber band between these two reference points was used as the longitudinal reference path. Because the fingertip contour was not necessarily bilaterally symmetric, this reference path was not assumed to coincide with the geometric or anatomical midline of the finger.

Separate rubber bands were used for longitudinal and lateral measurements. Each band was 1.1 mm wide and 1.1 mm thick, with an unstretched overall length of 120 mm. During marking, the overall band length was extended to 720 mm. The unstretched lengths of the marked measurement spans were 20 mm longitudinally and 10 mm laterally; these spans were extended to 120 mm and 60 mm, respectively. Thus, both measurement spans were stretched to six times their unstretched lengths. Equally spaced reference marks were drawn using a linear calibration jig with an overall length of 120 mm. Multiple bands were used to prevent ink contamination from obscuring the reference markings. Bands were reused across trials within each participant and replaced with new bands for each subsequent participant. The number of reference intervals was fixed for each measurement direction, whereas their physical spacing varied with the surface span during placement on the finger.

After each pickup action, the center of the ink mark left on the finger surface was visually identified. The distal reference point defined $y = 0$, and positive $y$-values followed the longitudinal reference path toward the selected DIP or IP flexion crease. For ink marks located away from this path, the experimenter visually estimated the corresponding longitudinal position relative to the reference markings along the path. Lateral coordinates were read along a local transverse surface path through the ink mark, bounded by the two lateral surface boundaries described below (Fig. 5). The central reference mark of the lateral band defined $x = 0$ at each measurement position and was not defined by the intersection with the longitudinal reference path. The longitudinal reference path and the local transverse measurement path were not necessarily orthogonal, and their orthogonality was not quantitatively verified. Thus, the recorded coordinates were operational surface-position indices rather than a strictly orthogonal Cartesian coordinate system. Positive x-values corresponded to the thumb side of the index finger and the outer lateral side of the thumb, whereas negative x-values corresponded to the middle-finger side of the index finger and the index-finger-facing side of the thumb.

The longitudinal measurement range extended along the finger surface from the distal reference point to the selected DIP or IP flexion crease. The lateral surface boundaries were operationally defined by extending the left and right nail–skin boundaries over the finger surface. For each contact mark, the lateral band was positioned along the local transverse surface path, and its endpoint reference marks were aligned with the intersections of this path and the two lateral surface boundaries. The band placement and extension were adjusted separately for each contact mark to match the local curved surface span at the longitudinal position being measured. Thus, the lateral band did not necessarily pass through the widest section of the finger, and a scale calibrated to the maximum finger width was not transferred unchanged to other positions. The lateral measurement span was defined along the curved skin surface, rather than by the width of a planar projection or a geometrically defined constant-y cross-section. Near the distal reference point, the band followed the rounded volar fingertip surface between the two lateral boundaries. Provided that these endpoints remained distinct, the surface path retained a finite length even where the projected fingertip contour narrowed. Thus, a longitudinal coordinate close to $y = 0$ did not imply a zero lateral measurement span. Lateral coordinates represented relative positions within the locally bounded surface span. Fig. 5(e) schematically illustrates the surface-coordinate concept. The distal reference point defines $y = 0$ along the longitudinal reference path, whereas the local transverse measurement span follows the curved skin surface between the two lateral boundaries. The line labeled $x = 0$ schematically connects the local central reference positions; it does not necessarily coincide with the longitudinal reference path or the anatomical midline. The schematic does not imply that a complete orthogonal grid was constructed on each participant’s finger.

The measurement spans contained 22 reference points in the longitudinal direction and 13 in the lateral direction, resulting in 21 and 12 intervals, respectively. Interpreting these intervals as equal fractions of each span assumes sufficiently uniform extension during placement. The central reference mark of the lateral band was assigned $x = 0$ and, under this assumption, represented the midpoint of the bounded surface path. This operational midpoint was not assumed to coincide with the anatomical midline. Finger asymmetry and curvature could affect the course of the lateral surface boundaries and the location of the local midpoint along the proximodistal direction. Normalization therefore expressed contact positions relative to the locally bounded surface span but did not fully compensate for individual differences in finger shape. The number of divisions was determined to maintain spatial correspondence with the tactile acuity distribution measurement in our previous study (Fig. 1), which sampled 8 points in the longitudinal direction and 5 points in the lateral direction, while providing higher spatial resolution for recording contact locations.

Contact coordinates were visually interpolated between adjacent reference markings and recorded to the nearest 0.1 grid interval. This increment describes the granularity of coordinate recording, not an independently validated estimate of localization accuracy or intra-rater repeatability. Its physical equivalent varied with finger dimensions and, in the lateral direction, with measurement position. Manual band placement, visual estimation of the longitudinal position of off-path marks, identification of the ink-mark center, local variations in band stretching, and viewing angle could introduce localization uncertainty. Band tension and contact pressure were not quantitatively measured during placement. All measurements were performed by the same experimenter using the same landmark definitions and placement procedure to reduce procedural variability.

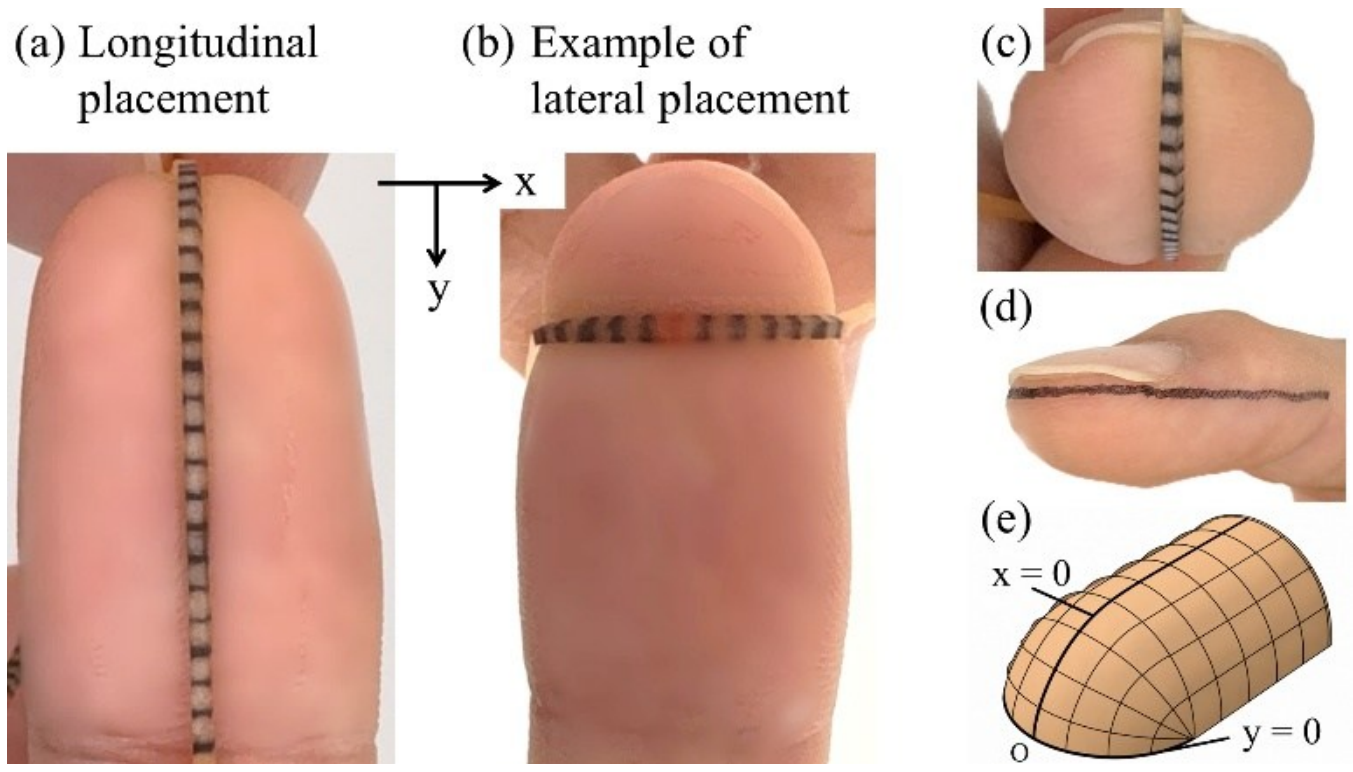

**Fig. 5.** Rubber-band placement and reference boundaries for contact localization. (a) Longitudinal placement. (b) An example of lateral placement. (c) Placement near the distal reference point ($y \approx 0$), viewed from the fingertip end. (d) Oblique view of the lateral surface boundaries marked on the skin, defined by extending the left and right nail–skin boundaries. (e) Schematic illustration of fingertip surface coordinates. Coordinate lines follow the curved surface and are not necessarily orthogonal.

The elastic band was selected to provide a fixed set of reference markings that could be fitted to different curved surface spans and used to read normalized positions directly. This method assumes sufficiently uniform stretching of the band during placement. Potential uncertainties associated with elastic stretching and alternative non-stretch measurement methods are discussed in Section V-C.

The spacing between adjacent reference marks was checked against a ruler with the bands stretched on a flat surface at different extensions. The intervals were observed to expand approximately proportionally, with no obvious localized differences in spacing. Before the experiment, band placement on the finger was also visually inspected, and no obvious differences in local stretch were observed between flatter and more curved regions. During coordinate measurement, band placement was adjusted to maintain approximately uniform spacing between adjacent reference marks along the surface path.

An additional within-examiner repeatability assessment was conducted using the index-finger and thumb contact marks obtained from a single pickup of a 2-mm-diameter sphere by one participant. The same examiner measured each unchanged contact mark five times at 5-min intervals without consulting previous readings. The rubber bands were removed and repositioned for each measurement. The sample standard deviations of the lateral and longitudinal readings were 0.055 and 0.084 normalized units for the index finger and 0.084 and 0.089 units for the thumb, respectively. The corresponding ranges (maximum minus minimum) were 0.100 and 0.200 units for the index finger and 0.200 units for both thumb coordinates. These results describe repeatability for the tested marks rather than accuracy relative to a known reference.

# IV. RESULTS

Fig. 6 shows the contact locations in normalized surface coordinates. Each point represents one pickup trial from one participant. Condition means were calculated by first averaging the five trials within each participant and then averaging across the 16 participants. The dashed ellipses summarize the dispersion of individual trial locations, with semiaxis lengths equal to twice the standard deviations along the principal axes of the covariance matrix. They describe contact-location variability rather than confidence regions for the mean. The longitudinal coordinate increases proximally from the distal reference point ($y = 0$), while lateral displacement is measured relative to the operational local center.

Fig. 7 displays the condition means on schematic fingertip outlines to illustrate their relative locations and diameter-dependent changes. The longitudinal coordinate was scaled to the schematic length, and lateral displacement was displayed as a fraction of the local schematic width at each longitudinal position. This display represents normalized surface coordinates rather than a top-view projection of the finger. The outlines do not reconstruct individual anatomy or physical surface distances. Connecting lines indicate the order of sphere-diameter conditions, not movement trajectories.

To examine the effect of sphere diameter on contact location during the pickup task, multivariate repeated-measures tests were conducted separately for the index finger and thumb. The five trials were first averaged within each participant and sphere-diameter condition, with participants treated as the independent sampling units. For each participant, five orthogonal contrasts across the six diameter conditions were calculated separately for lateral position (x) and longitudinal position (y), yielding a 10-dimensional contrast vector. The overall effect of sphere diameter was assessed using a one-sample Hotelling’s $T^2$ test of whether the mean contrast vector differed from zero, equivalent to a multivariate repeated-measures test of equality across conditions. Post hoc comparisons used paired Hotelling’s $T^2$ tests on the two-dimensional coordinate differences within participants, with Holm–Bonferroni correction applied to the 15 condition pairs separately for each digit. These multivariate tests assume independent participants, multivariate normality of the contrast or difference vectors, and nonsingular covariance matrices; they do not require sphericity.

To examine axis-specific effects, separate univariate repeated-measures ANOVAs were conducted for lateral (x) and longitudinal (y) coordinates using the participant-level condition means. Sphericity was assessed using Mauchly’s test separately for each digit and coordinate. When sphericity was rejected at the .05 significance level, Greenhouse–Geisser-corrected degrees of freedom and p-values were reported.

For the index finger, the main effect of sphere diameter on contact location was statistically significant ($\text{Wilks}'\Lambda = 0.0652, \text{Hotelling's } \mathrm{T}^2 = 215.10,\ F(10,6) = 8.60, p < .01$). Post hoc comparisons identified significant differences between all condition pairs except the 1.5-mm and 2.0-mm conditions (all remaining $(p_{\mathrm{Holm}} < .05)$). The participant-level mean ± SD coordinates for the 1.5-mm condition were $(\mathrm{x} = -0.15 \pm 1.14)$ and $(\mathrm{y} = 3.43 \pm 1.12)$ grid units. For the 2.0-mm condition, the corresponding values were $(\mathrm{x} = 0.04 \pm 1.02)$ and $(\mathrm{y} = 3.75 \pm 1.15)$ grid units. Mauchly’s test rejected sphericity for both lateral position $(W = 0.102, p < .01)$ and longitudinal position $(W = 0.093, p < .01)$. With Greenhouse–Geisser correction, sphere diameter significantly affected longitudinal position $(F(2.26,33.83) = 49.67, p < .001, \eta_p^2 = 0.768,\ \varepsilon_{GG} = 0.451)$ and lateral position $(F(2.87,43.02) = 20.65, p < .001, \eta_p^2 = 0.579, \varepsilon_{GG} = 0.574)$.

For the thumb, sphere diameter also significantly affected contact location ($\text{Wilks}'\Lambda = 0.0447, \text{Hotelling's } \mathrm{T}^2 = 320.46,\ F(10,6) = 12.82, p < .01$). Post hoc comparisons likewise identified significant differences between all condition pairs except the 1.5-mm and 2.0-mm conditions (all remaining $(p_{Holm} < .05)$). The participant-level mean ± SD coordinates were $(\mathrm{x} = 2.10 \pm 0.91)$ and $(\mathrm{y} = 3.43 \pm 1.36)$ grid units for the 1.5-mm condition, and $(\mathrm{x} = 1.97 \pm 0.92)$ and $(\mathrm{y} = 3.46 \pm 1.20)$ grid units for the 2.0-mm condition. Mauchly’s test did not reject sphericity for lateral position $(W = 0.236, (p = .168)$ or longitudinal position $(W = 0.199, p = .099)$; therefore, uncorrected degrees of freedom were reported. Sphere diameter significantly affected longitudinal position $(F(5,75) = 16.36, p < .001,\ \eta_p^2 = 0.522)$ and lateral position $(F(5,75) = 100.03, p < .001, \eta_p^2 = 0.870)$. The absence of a significant difference between the 1.5-mm and 2.0-mm conditions for either digit should not be interpreted as evidence of equivalence.

Contact locations are reported in normalized grid units. Dividing the mean longitudinal surface length by the 21 reference intervals gives a nominal average interval length of 1.46 mm for the index finger and 1.82 mm for the thumb, assuming uniform interval spacing. In the lateral direction, the physical length of a grid interval depended on both the participant and the local surface span at the measurement position. Therefore, no single millimeter conversion was applied to the lateral coordinates.

To characterize between-participant variability in longitudinal contact position, linear mixed-effects models (LMMs) were fitted separately for the index finger and thumb. Sphere diameter was included as a categorical fixed effect, with the 1.0-mm condition as the reference, and participant identity was included as a random intercept. For both digits, each diameter condition above 1.0 mm had a significantly more proximal estimated contact position than the reference condition (all $p < .001$). The fixed-effect coefficient ($\beta$) represents the estimated mean difference in longitudinal contact position, in grid units, relative to the 1.0-mm condition. The estimated difference between the 7.0-mm and 1.0-mm conditions was numerically greater for the index finger ($\beta = 3.589$) than for the thumb ($\beta = 2.428$) ; this was a descriptive comparison rather than a formal test of a between-digit difference.

The random-intercept variances were 0.822 for the index finger and 0.473 for the thumb, and the residual variances were 0.088 and 0.077, respectively. These random-intercept variances represent between-participant variation in baseline normalized longitudinal coordinates after accounting for sphere diameter. Their units are squared grid units and should not be interpreted as anatomical displacement in millimeters. The variance may reflect differences in finger anatomy, preferred approach posture, and systematic localization offsets, which were not separately identified by the model. The random-intercept variance represented 90.3% of the remaining model variance for the index finger and 86.0% for the thumb, calculated as the random-intercept variance divided by the sum of the random-intercept and residual variances.

Trial-to-trial reliability was separately assessed using the intraclass correlation coefficient ICC(3,1), based on a two-way mixed-effects model, single measurement, and consistency definition, with repeated trials treated as the fixed measurement factor. Across sphere conditions, ICC values ranged from 0.886 to 0.914 for the index finger and from 0.822 to 0.892 for the thumb (all $p < .001$). These ICC values describe consistency across repeated pickup trials and include both behavioral and measurement variability. They should not be interpreted as repeatability of repeated measurements of an unchanged contact mark.

The box plots shown in Fig. 8 and Fig. 9 summarize the mean centroid positions of ink-marked regions for each participant, plotted under the same normalized surface-coordinate system as the scatter plot described above. The horizontal axis represents the diameter of the stainless-steel spheres, while the vertical axis represents the centroid positions (either lateral or longitudinal), allowing for a quantitative comparison of changes in contact positions as the diameter increases. The unit of the vertical axis is given in normalized grid units. Decimal point values for centroid positions were obtained by visually interpolating between adjacent grid markings. The X markers in the figure represent the average values for each diameter condition.

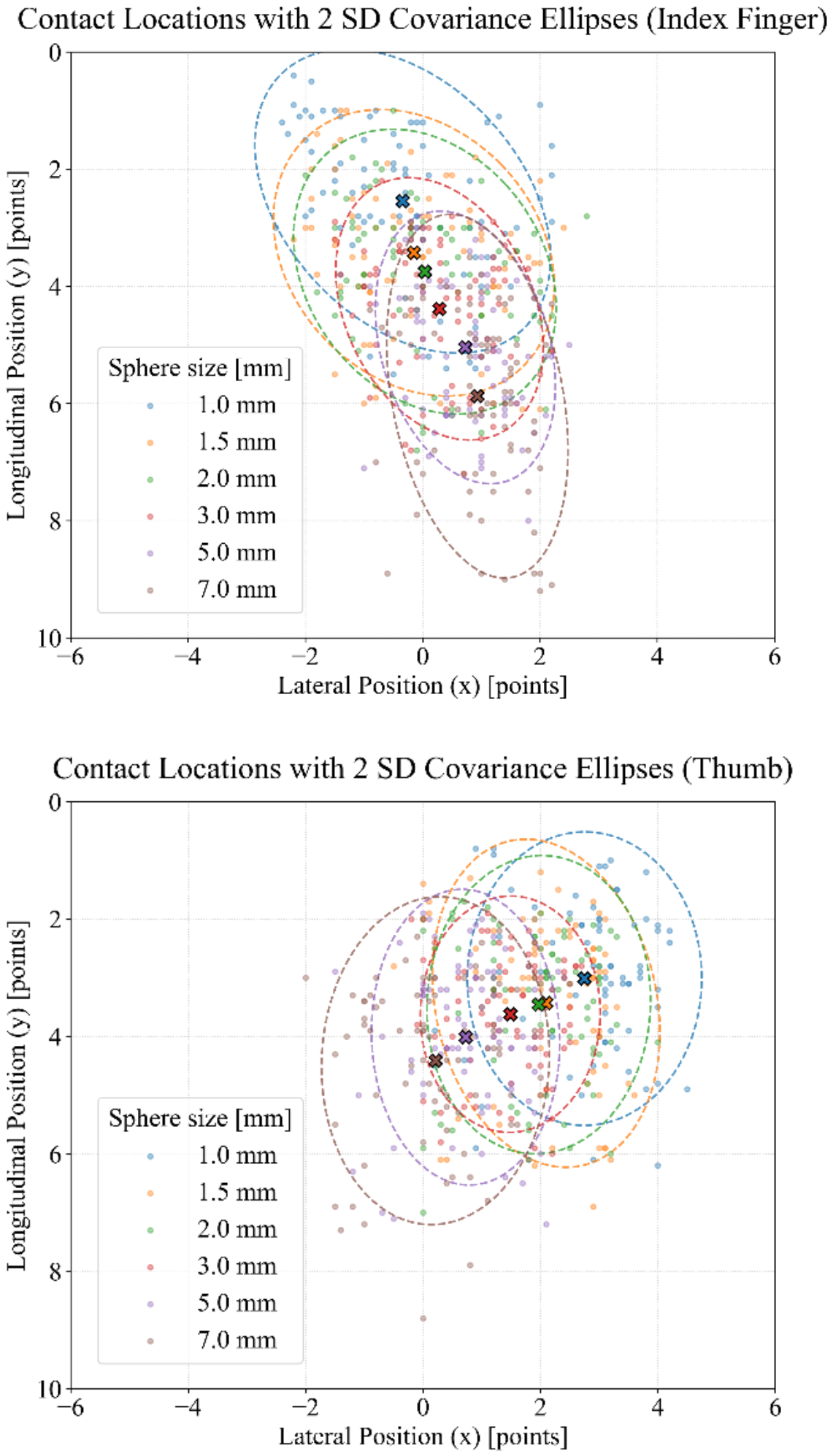

**Fig. 6.** Contact locations across sphere diameters for the index finger (top) and thumb (bottom). Points represent individual trials, crosses indicate condition means, and dashed ellipses show 2 SD covariance contours.

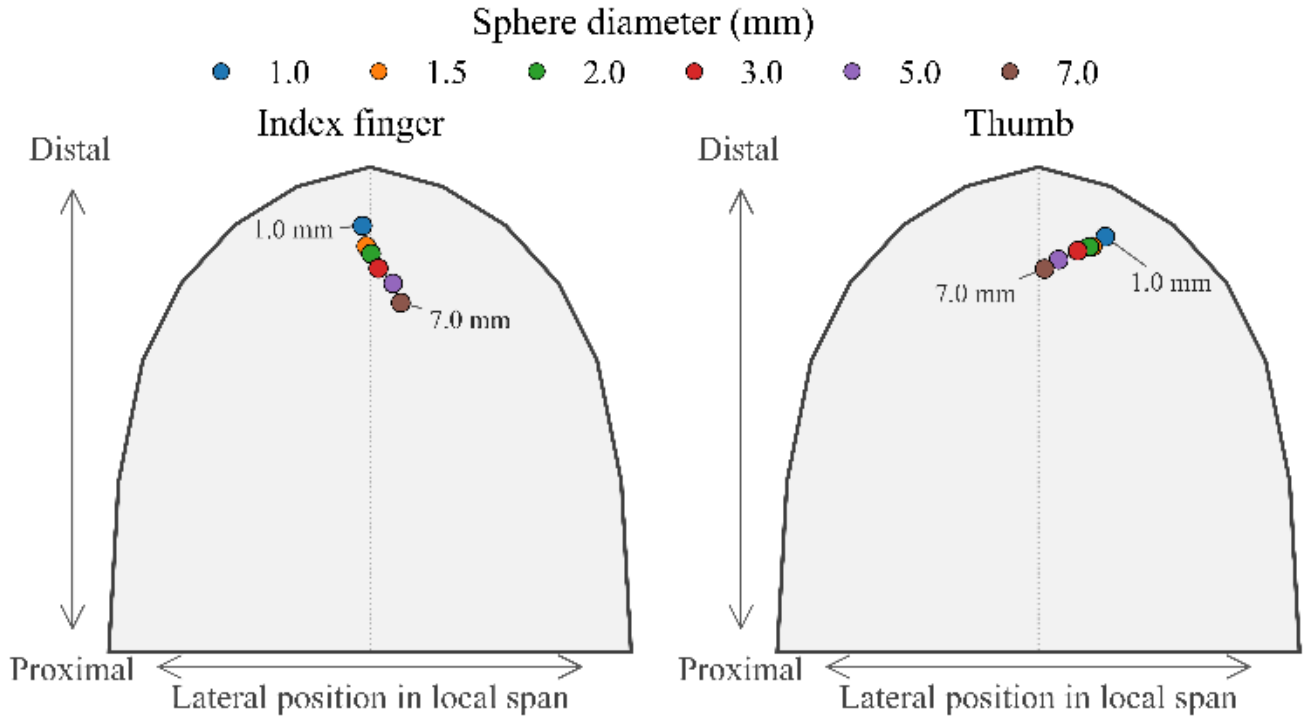

**Fig. 7.** Mean contact locations across sphere diameters on schematic fingertip outlines. Colored markers indicate condition means, connected in increasing diameter order. The central dotted line indicates the operational local center (x = 0) and does not necessarily correspond to the anatomical midline.

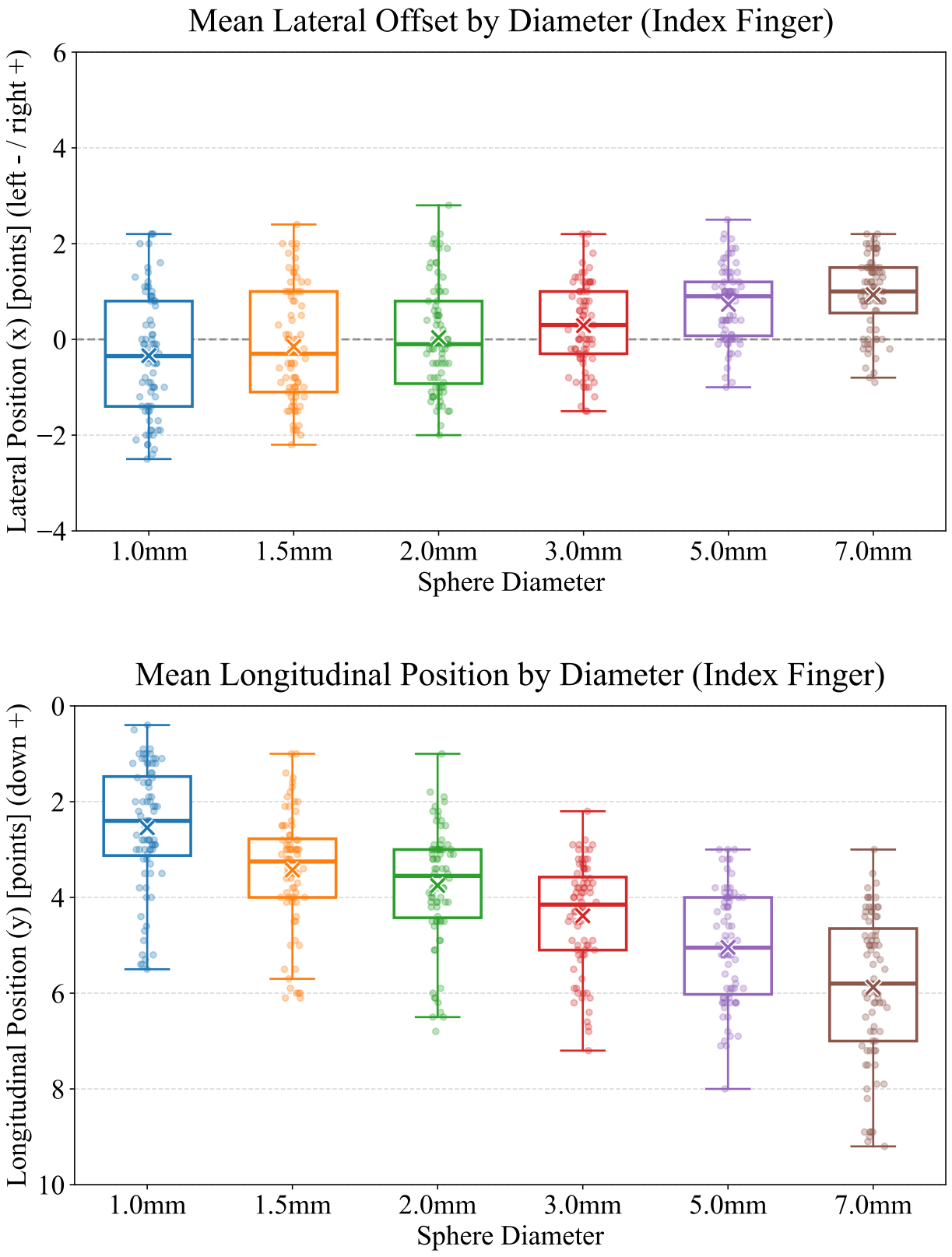

**Fig. 8.** Box plots of mean pinch centroid positions at the index finger (top: lateral, bottom: longitudinal). In each boxplot, the x marker represents the mean across participants.

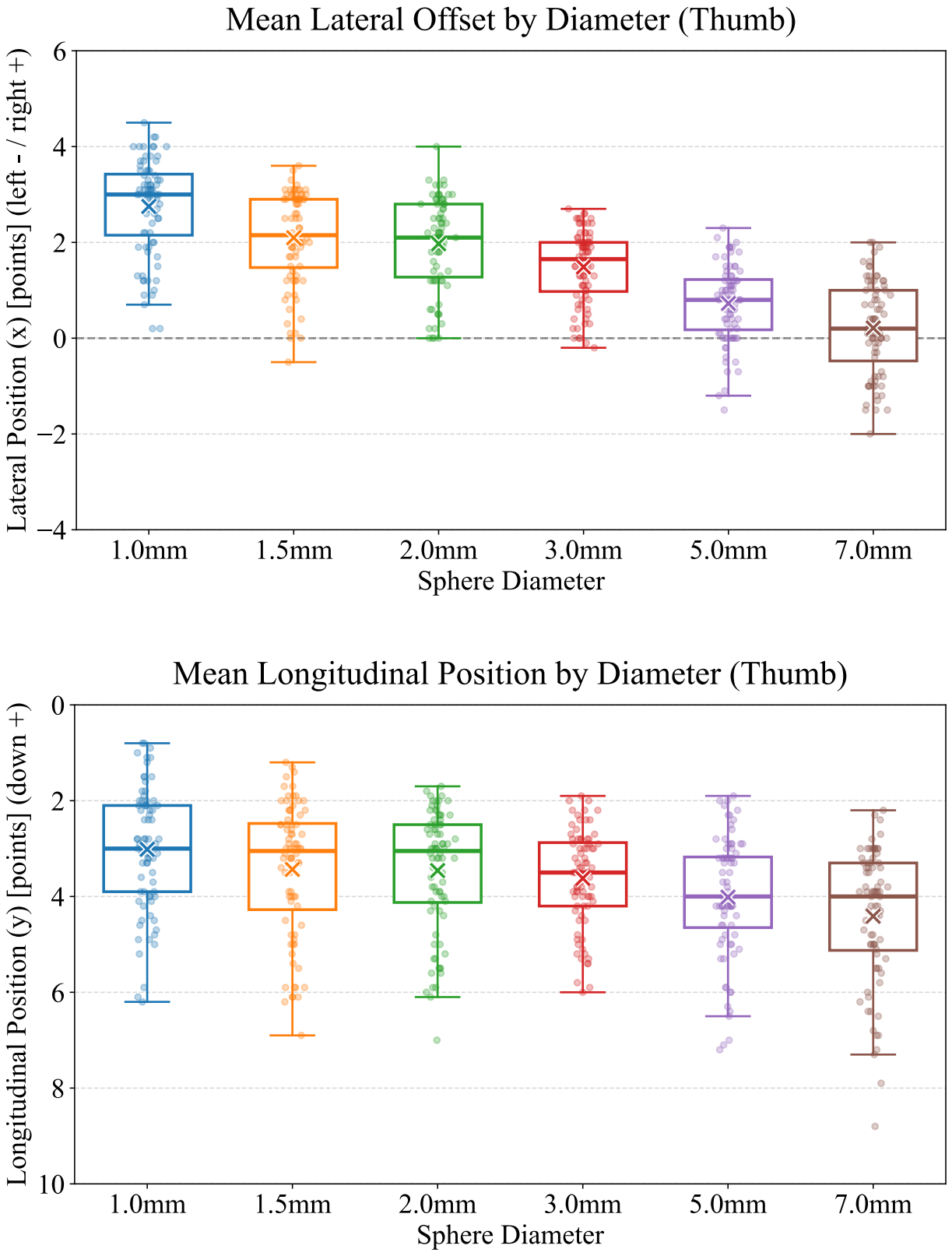

**Fig. 9.** Box plots of mean pinch centroid positions at the thumb (top: lateral, bottom: longitudinal). In each boxplot, the x marker represents the mean across participants.

## V. DISCUSSION

### *A. Biomechanical necessities and sensory strategies*

Fig. 6–Fig. 9 summarize contact locations for both digits. For both fingers, contact positions systematically shifted toward the distal fingertip as object size decreased, with a more pronounced shift for the index finger. One plausible explanation is that geometric and biomechanical constraints favor distal contact when picking up very small objects from a flat surface, helping to avoid interference between the supporting surface and the finger pad, fingernail, or adjacent skin.

This distal-to-proximal contact pattern is qualitatively consistent with previously reported psychophysical maps showing that tactile acuity gradually increases from the finger pad toward the distal tip [5]. Mechanistically, the distal hemispherical region is densely innervated by slowly adapting type I (SA I) and fast adapting type I (FA I) mechanoreceptors [3][12]. SA I afferents provide critical edge and local feature information, whereas FA I afferents are specialized for detecting transient contact events and micro-slips. Recent findings by Afzal et al. [4] demonstrated that humans rely on submillimeter skin displacements to perceive friction and slipperiness during initial object contact. Rather than acting independently, evolutionary and developmental mechanisms may have enriched sensory resources precisely at the distal regions where biomechanical demands for delicate manipulation are highest.

The pairwise comparisons detected no significant difference in contact location between the 1.5-mm and 2.0-mm sphere conditions for either digit. This result indicates that a difference was not statistically detected under the present experimental conditions; it does not establish equivalence between these conditions. Because finger posture and approach kinematics were not measured, the present data cannot determine whether participants used a common pinch configuration for these two sphere sizes.

The dispersion of contact locations should be considered together with the repeated-measures results. After accounting for sphere diameter, the random-intercept variance represented 90.3% of the remaining model variance for the index finger and 86.0% for the thumb. These between-participant differences may reflect finger anatomy, preferred approach posture, and systematic localization offsets, which were not separately identified. The trial-to-trial ICC values describe consistency across repeated pickup trials, combining behavioral and measurement variability. They therefore do not independently establish localization accuracy or exclude systematic measurement errors.

Future experiments could compare otherwise identical objects picked up from a flat surface with objects suspended without substrate contact while controlling the approach direction. This comparison would help distinguish substrate-related clearance constraints from other determinants of contact location. Additional manipulation of tactile feedback would be required to more directly isolate sensory contributions.

## *B. Lateral Asymmetries and Task-Dependent Contact Strategies*

The lateral distribution of contact positions differed between the index finger and thumb and varied systematically with object size. For the index finger, smaller objects were contacted preferentially on the middle-finger side of the local central reference mark, whereas contact coordinates shifted toward and beyond $x = 0$ as object size increased. This pattern is consistent with our previous finding that tactile acuity near the distal fingertip is higher on the middle-finger side than on the thumb side [5]. These results indicate that lateral contact location is not determined solely by which side of the finger is generally used during grasping, but also by the specific demands of the task. In the present task, picking up small objects from a flat surface may preferentially engage the middle-finger-side region of the distal index finger.

The thumb exhibited a different but similarly systematic asymmetry. Contact positions were consistently biased toward the outer side of the thumb relative to the operational local reference center across sphere diameters, with a stronger bias for smaller spheres. This pattern differs from previous reports showing frequent use of the inner, index-facing surface of the thumb during everyday grasping [8]. One possible explanation is the difference in task context. General grasping often involves power or lateral pinch configurations in free space, whereas picking up small objects from a flat surface may require an oblique approach that increases contact with the outer lateral surface of the thumb. Notably, the observed outer-side bias is also consistent with our previous finding that tactile acuity is higher on the outer side of the thumb than on the inner side [5]. On the other hand, because approach kinematics were not measured or experimentally controlled, the present study cannot determine whether the observed asymmetry primarily reflects the approach trajectory itself or a more general preference for using the outer side of the thumb. For the same reason, it remains unclear whether the bias would persist if the approach direction were constrained to be perpendicular to the supporting surface.

Taken together, the present results indicate a qualitative spatial correspondence between region-specific contact behavior and previously reported spatial variations in tactile acuity under the tested pickup conditions. This observation motivates further investigation into the potential functional relationship between tactile acuity and the recruitment of different fingertip regions during object manipulation. Repeated use of particular skin regions could contribute to this relationship through long-term use-dependent plasticity [33]. At the same time, the present data do not establish a causal relationship between contact behavior and tactile acuity, and the observed spatial differences in acuity are also likely constrained by relatively stable peripheral factors such as mechanoreceptor distribution and skin mechanics. More broadly, these region-specific characteristics may be considered in the context of the functional specialization of the human hand for dexterous manipulation. Previous work has demonstrated close relationships among precision gripping, hand morphology, and tool-related behaviors in humans and other hominoids [34]. Thus, the correspondence observed here between contact behavior and tactile acuity may reflect not only experience-dependent processes, but also longer-term functional and biological constraints associated with dexterous hand use. Comparative studies across tasks and species may help clarify how such region-specific patterns emerge.

## *C. Limitations and Methodological Considerations*

The present study has several limitations that warrant consideration. First, object mass increased with sphere diameter, from 0.004 g to 1.423 g, because all spheres were made of stainless steel. The present design therefore cannot separate the effects of object size from those of mass. Although geometric clearance may influence initial contact, anticipated load and force-management strategies during lifting may also have affected contact selection and ink transfer.

Second, the sample comprised 16 participants, limiting the precision of population-level estimates and the assessment of individual differences. All participants performed the task with the right hand, and only one was left-handed. The present study therefore cannot establish whether the observed contact patterns generalize across handedness or between hands.

Third, although naturalistic pinching behavior under the present laboratory conditions was prioritized without constraining grasping force, variations in applied force could have affected the extent of ink transfer. Regional differences in epidermal thickness and skin compliance may influence not only the magnitude of tissue deformation but also the spatial distribution of normal and tangential stresses. Consequently, the magnitude and effective direction of force transmitted through the skin to the mechanoreceptors may differ between the distal tip and the broader finger pad. These biomechanical differences could affect contact-patch growth, the selected contact strategy, and the subsequent localization of the transferred ink mark, but they were not measured in the present study. While practice trials reduced the likelihood of excessive force, future work incorporating real-time force tracking should examine how contact patch growth and tissue deformation dynamics evolve across the reach, initial contact, and lift phases. Individual differences in nail length may also have influenced fingertip posture and contact selection, particularly when picking up small spheres from a flat surface. Although participants did not use their fingernails to grasp or lift the spheres, the potential influence of nail length on contact locations cannot be excluded.

Fourth, the stamp ink may have altered friction at the skin–object interface. Although the spheres were abraded using #240 sandpaper to reduce ink-related slippage, friction was not quantitatively measured, and an influence on participants’ contact strategies could not be excluded. Ink-film thickness and wetness were also not quantitatively controlled. Variations in ink amount or wetness may have affected the extent and shape of the transferred mark and, if the transfer was asymmetric, its visually estimated center.

Fifth, the coordinate system depended on manual band placement and visual reading. Longitudinal positions of marks away from the reference path were estimated visually, and the longitudinal and local transverse paths were not necessarily orthogonal. Finger asymmetry and curvature could also affect the selection of lateral boundaries and the position of the local central reference mark. The reported lateral offsets therefore describe positions relative to this operational reference, rather than deviations from an independently established anatomical midline. Because contact positions shifted longitudinally with sphere diameter, changes in the local reference could contribute to the apparent lateral shifts. Their contribution was not quantified. Recording coordinates to the nearest 0.1 grid interval does not account for these uncertainties or for those arising from band stretching, skin deformation, and ink-mark identification. Because band tension and contact pressure were not measured, tension-induced skin deformation and its contribution to localization error could not be quantified. Although reference-mark spacing was checked against a ruler on a flat surface and visually inspected during placement on the finger, local strain uniformity on the curved skin surface was not quantitatively assessed. Nonuniform stretching could have resulted in unequal physical lengths of the reference intervals within a measurement span, introducing errors into the normalized contact coordinates. Moreover, if the degree of nonuniform stretching varied across measurement locations or participants, it could have contributed to the observed differences in contact positions across sphere diameters and participants. The magnitude and direction of these potential errors remain unknown.

A non-stretch measurement method could reduce uncertainties associated with nonuniform elastic stretching. For example, a non-stretch string could be placed along the curved fingertip surface to measure both the distance from the reference point to the contact location and the total reference span. The normalized contact coordinate could then be obtained by scaling the ratio of these two distances to the corresponding coordinate range. This approach would eliminate the need to assume uniform elastic stretching, although uncertainties associated with manual placement, skin deformation, and visual identification of the ink-mark center would remain. Future studies should compare elastic and non-stretch measurement methods to assess their localization accuracy and repeatability.

The additional within-examiner assessment was limited to one unchanged contact mark per finger from one participant and one sphere diameter. It provides a preliminary assessment of repeatability for these marks but does not establish measurement accuracy or repeatability across participants, contact regions, sphere diameters, or examiners.

Finally, the experiment examined only spherical objects in a specific flat-surface pickup task. The frictional properties and compliance of the melamine-faced supporting surface may have influenced sphere stability, approach trajectory, and initial contact planning. These properties were neither quantitatively measured nor experimentally manipulated. Their effects therefore cannot be separated from those of object geometry, and the present findings should be interpreted as specific to the tested supporting surface and pickup task. Complex object geometries and deformable objects may recruit different fingertip regions. For deformable objects, contact-patch growth would alter the effective geometry, frictional interaction, and tactile feedback during pickup. Consequently, the size-dependent distal-to-proximal shift may differ from that observed for rigid stainless-steel spheres.

### *D. Engineering Implications*

The present findings provide task-specific guidance for selecting the coverage and placement priorities of fingertip sensing and stimulation elements. For interfaces intended primarily for small-object pickup from flat surfaces, distal fingertip regions should be prioritized. Interfaces intended to accommodate a broader range of object sizes should extend coverage from the distal tip toward the proximal pad. The observed thumb contact pattern further supports including the outer lateral surface among the candidate coverage regions, rather than restricting the interface to the central pad. These recommendations concern the tested pickup task, and the lateral findings should be interpreted relative to the operational reference used in this study.

When the available number of elements is limited, the contact distributions can be used to weight candidate placements according to the intended object-size range. For example, a layout for small-object manipulation could concentrate coverage in distal regions, whereas a layout for handling multiple object sizes could distribute elements across the distal-to-proximal contact range. In prototype development, the normalized contact maps could be mapped onto the user's fingertip geometry and used to identify regions that would otherwise remain uncovered. This provides a practical basis for evaluating task-dependent layouts, although their performance advantage over uniform layouts remains to be tested.

Coverage selection and element spacing require complementary evidence. The present contact maps inform where elements should be placed, while the regional tactile-acuity measurements in [5] provide perceptual information for evaluating spacing within those regions. Because lateral grid intervals varied in physical length across participants and measurement positions, the contact maps alone do not establish an actuator pitch in millimeters. Final spacing should be evaluated using the actual interface technology, element size, mechanical or electrical coupling, and intended perceptual task. Likewise, preferential allocation of dynamic functionality to distal regions remains a design hypothesis requiring separate validation.

## VI. CONCLUSION

This study investigated how fingertip contact locations vary across different sphere-diameter conditions during pickup from a flat surface. Using a curved-surface normalized coordinate system, the results demonstrated systematic shifts in contact locations toward the distal fingertip for smaller spheres and toward the broader finger pad for larger spheres. Furthermore, lateral asymmetries were observed, including an outer-side bias of the thumb relative to the operational local reference center and a middle-finger-side shift of the index finger.

These findings suggest a qualitative spatial correspondence between contact behavior and fingertip sensory organization under the tested pickup conditions. However, this correspondence does not establish a causal or predictive relationship between tactile acuity and contact behavior. In addition, because sphere diameter and mass increased together, the observed contact-location changes should be interpreted in the context of their combined variation under the constraints of the tested flat-surface pickup task, rather than as the isolated effect of object geometry.

From an engineering perspective, these findings offer task-specific principles for region-aware design in tactile displays and humanoid robotics, emphasizing the prioritization of sensing and actuation resources at distal and lateral fingertip zones.

## Acknowledgment

This work was supported by JST A-STEP Grant Number JPMJTR23RC and JSPS KAKENHI Grant Number 26H02526.

## References

[1] K. O. Johnson and J. R. Phillips, “Tactile spatial resolution. I. Two-point discrimination, gap detection, grating resolution, and letter recognition,” Journal of Neurophysiology, vol. 46, no. 6, pp. 1177–1192, Dec. 1981, doi: 10.1152/jn.1981.46.6.1177.

[2] J. C. Craig, “Grating orientation as a measure of tactile spatial acuity,” Somatosensory & Motor Research, vol. 16, no. 3, pp. 197–206, Jan. 1999, doi: 10.1080/08990229970456.

[3] R. S. Johansson and A. B. Vallbo, “Tactile sensibility in the human hand: relative and absolute densities of four types of mechanoreceptive units in glabrous skin.,” The Journal of Physiology, vol. 286, no. 1, pp. 283–300, 1979, doi: 10.1113/jphysiol.1979.sp012619.

[4] N. Afzal et al., “Submillimeter Lateral Displacement Enables Friction Sensing and Awareness of Surface Slipperiness,” IEEE Transactions on Haptics, vol. 15, no. 1, pp. 20–25, Jan. 2022, doi: 10.1109/TOH.2021.3139890.

[5] M. Sobue, S. Kato, I. Mizoguchi, and H. Kajimoto, “Measuring the Distribution of Tactile Acuity at the Index Finger and Thumb Fingertips,” IEEE Transactions on Haptics, vol. 18, no. 3, pp. 663–670, Jul. 2025, doi: 10.1109/TOH.2025.3580707.

[6] M. Sobue, I. Mizoguchi, and H. Kajimoto, “Examining the Significance of Fingertip Tactile Acuity Distribution Through Contact Position Measurement During Pickup Movements,” in 2026 IEEE Haptics Symposium (HAPTICS), Mar. 2026, pp. 1–7. doi: 10.1109/HAPTICS66823.2026.11495462.

[7] C. L. Taylor and R. J. Schwarz, “The anatomy and mechanics of the human hand,” Artif Limbs, vol. 2, no. 2, pp. 22–35, May 1955.

[8] F. Gonzalez, F. Gosselin, and W. Bachta, “Analysis of Hand Contact Areas and Interaction Capabilities During Manipulation and Exploration,” IEEE Transactions on Haptics, vol. 7, no. 4, pp. 415–429, Oct. 2014, doi: 10.1109/TOH.2014.2321395.

[9] S. Pratap, Y. Hatta, K. Ito, and S. M. Hazarika, “Understanding Grasp Synergies During Reach-to-Grasp Using an Instrumented Data Glove,” IEEE Sensors Journal, vol. 25, no. 4, pp. 6133–6150, Feb. 2025, doi: 10.1109/JSEN.2024.3523512.

[10] S. Pratap, K. Ito, and S. M. Hazarika, “Synergistic grasp analysis: A cross-sectional exploration using a multi-sensory data glove,” Wearable Technologies, vol. 6, p. e2, Jan. 2025, doi: 10.1017/wtc.2024.25.

[11] J. Z. Zheng, S. De La Rosa, and A. M. Dollar, “An investigation of grasp type and frequency in daily household and machine shop tasks,” in 2011 IEEE International Conference on Robotics and Automation, May 2011, pp. 4169–4175. doi: 10.1109/ICRA.2011.5980366.

[12] A. B. Vallbo and R. S. Johansson, “Properties of cutaneous mechanoreceptors in the human hand related to touch sensation,” Hum Neurobiol, vol. 3, no. 1, pp. 3–14, 1984.

[13] G. Corniani and H. P. Saal, “Tactile innervation densities across the whole body,” Journal of Neurophysiology, vol. 124, no. 4, pp. 1229–1240, Oct. 2020, doi: 10.1152/jn.00313.2020.

[14] N. Afzal et al., “Role of arm reaching movement kinematics in friction perception at initial contact with smooth surfaces,” The Journal of Physiology, vol. 602, no. 9, pp. 2089–2106, 2024, doi: 10.1113/JP286027.

[15] L. R. Edmondson, A. Jiménez Rodríguez, and H. P. Saal, “Expansion and contraction of resource allocation in sensory bottlenecks,” eLife, vol. 11, p. e70777, Aug. 2022, doi: 10.7554/eLife.70777.

[16] J. R. Phillips and K. O. Johnson, “Tactile spatial resolution. III. A continuum mechanics model of skin predicting mechanoreceptor responses to bars, edges, and gratings,” Journal of Neurophysiology, vol. 46, no. 6, pp. 1204–1225, Dec. 1981, doi: 10.1152/jn.1981.46.6.1204.

[17] M. Wong, R. M. Peters, and D. Goldreich, “A Physical Constraint on Perceptual Learning: Tactile Spatial Acuity Improves with Training to a Limit Set by Finger Size,” J. Neurosci., vol. 33, no. 22, pp. 9345–9352, May 2013, doi: 10.1523/JNEUROSCI.0514-13.2013.

[18] M. R. Longo and R. Tucciarelli, “Is there handedness for tactile acuity? A systematic review and meta-analysis,” Laterality, vol. 31, no. 5, pp. 523–555, Sep. 2026, doi: 10.1080/1357650X.2026.2671776.

[19] R. Nataraj and Z.-M. Li, “Integration of marker and force data to compute three-dimensional joint moments of the thumb and index finger digits during pinch,” Computer Methods in Biomechanics and Biomedical Engineering, vol. 18, no. 6, pp. 592–606, Apr. 2015, doi: 10.1080/10255842.2013.820722.

[20] T. Sagisaka, Y. Ohmura, A. Nagakubo, K. Ozaki, and Y. Kuniyoshi, “Development and Applications of High-Density Tactile Sensing Glove,” in Haptics: Perception, Devices, Mobility, and Communication, P. Isokoski and J. Springare, Eds., Berlin, Heidelberg: Springer, 2012, pp. 445–456. doi: 10.1007/978-3-642-31401-8_40.

[21] P. Ruppel and J. Zhang, “Elastic Tactile Sensor Glove for Dexterous Teaching by Demonstration,” Sensors, vol. 24, no. 6, Art. no. 1912, Jan. 2024, doi: 10.3390/s24061912.

[22] K. Sakuma et al., “Wearable Nail Deformation Sensing for Behavioral and Biomechanical Monitoring and Human-Computer Interaction,” Sci Rep, vol. 8, no. 1, p. 18031, Dec. 2018, doi: 10.1038/s41598-018-36834-x.

[23] N. Fallahinia and S. A. Mascaro, “Real-Time Tactile Grasp Force Sensing Using Fingernail Imaging via Deep Neural Networks,” IEEE Robotics and Automation Letters, vol. 7, no. 3, pp. 6558–6565, Jul. 2022, doi: 10.1109/LRA.2022.3173751.

[24] S. Kon, K. Ushiyama, I. Mizoguchi, and H. Kajimoto, “Bare finger tactile sensing for edge orientation and contact position using excitation from fingernail,” Sci Rep, vol. 15, no. 1, p. 7453, Mar. 2025, doi: 10.1038/s41598-025-91970-5.

[25] S. Brahmbhatt, C. Ham, C. C. Kemp, and J. Hays, “ContactDB: Analyzing and Predicting Grasp Contact via Thermal Imaging,” in 2019 IEEE/CVF Conference on Computer Vision and Pattern Recognition (CVPR), Jun. 2019, pp. 8701–8711. doi: 10.1109/CVPR.2019.00891.

[26] “VIPER - Real Time Tracking Redefined.” Accessed: Oct. 03, 2025. [Online]. Available: https://polhemus.com/viper

[27] B. Delhaye, P. Lefèvre, and J.-L. Thonnard, “Dynamics of fingertip contact during the onset of tangential slip,” J R Soc Interface, vol. 11, no. 100, p. 20140698, Nov. 2014, doi: 10.1098/rsif.2014.0698.

[28] “Latero – Tactile Labs.” Accessed: Oct. 03, 2025. [Online]. Available: https://tactilelabs.com/product/latero/

[29] Y. Ujitoko, T. Taniguchi, S. Sakurai, and K. Hirota, “Development of Finger-Mounted High-Density Pin-Array Haptic Display,” IEEE Access, vol. 8, pp. 145107–145114, 2020, doi: 10.1109/ACCESS.2020.3015058.

[30] V. Shen, T. Rae-Grant, J. Mullenbach, C. Harrison, and C. Shultz, “Fluid Reality: High-Resolution, Untethered Haptic Gloves using Electroosmotic Pump Arrays,” in Proceedings of the 36th Annual ACM

Symposium on User Interface Software and Technology, in UIST ’23. New York, NY, USA: Association for Computing Machinery, Oct. 2023, pp. 1–20. doi: 10.1145/3586183.3606771.

[31] M. Sobue, I. Mizoguchi, and H. Kajimoto, “Optimal design of electrode placement in electro-tactile display and cutaneous sensory presentation to multiple fingers,” in Proceedings of the Extended Abstracts of the CHI Conference on Human Factors in Computing Systems, in CHI EA ’25. New York, NY, USA: Association for Computing Machinery, Apr. 2025, pp. 1–5. doi: 10.1145/3706599.3721198.

[32] J.-H. Youn, A. Israr, and C. Shultz, “Pushing the Boundary: Force Sensitivity at the Edges of the Finger for Mixed Reality Haptics,” in 2025 IEEE World Haptics Conference (WHC), July 2025, pp. 478–484. doi: 10.1109/WHC64065.2025.11123250.

[33] W. M. Jenkins, M. M. Merzenich, M. T. Ochs, T. Allard, and E. Guic-Robles, “Functional reorganization of primary somatosensory cortex in adult owl monkeys after behaviorally controlled tactile stimulation,” Journal of Neurophysiology, vol. 63, no. 1, pp. 82–104, Jan. 1990, doi: 10.1152/jn.1990.63.1.82.

[34] M. W. Marzke, “Precision grips, hand morphology, and tools,” American Journal of Physical Anthropology, vol. 102, no. 1, pp. 91–110, 1997, doi: 10.1002/(SICI)1096-8644(199701)102:1<91::AID-AJPA8>3.0.CO;2-G.

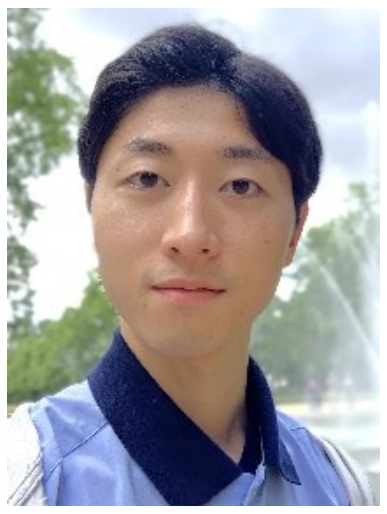

**Michiru Sobue** (Member, IEEE) received the B.E. degree in 2024 and the M.E. degree in 2026 from The University of Electro-Communications, Tokyo, Japan, where he is currently pursuing the Ph.D. degree. His research interests include tactile perception, tactile acuity, and haptic interfaces.

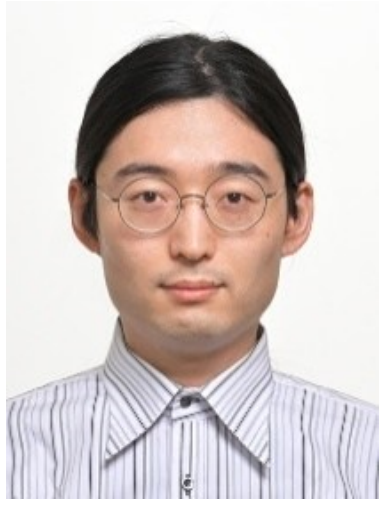

**Izumi Mizoguchi** (Member, IEEE) completed his B.C.S. degree at the Tokyo University of Technology in 2016, an M.E. degree, and Ph.D. in Engineering in 2018 and 2021 at the University of Electro-Communications. He is currently an Assistant Professor in the Graduate School of Informatics and Engineering, at the University of Electro-Communications. He researches virtual reality and human augmentation.

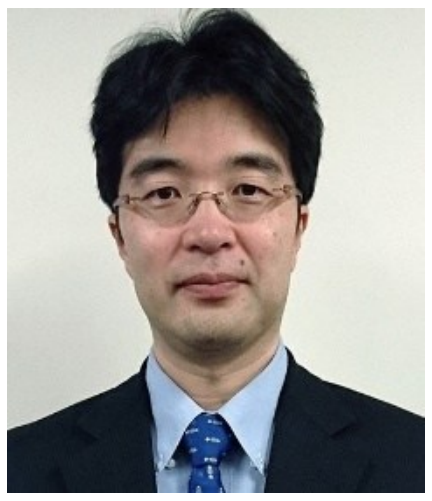

**Hiroyuki Kajimoto** (Member, IEEE) completed his Ph.D. degree in information science and technology at The University of Tokyo, Japan, in 2004. He is currently a Professor at the Department of Informatics, University of Electro-Communications, Japan. His research interests include tactile displays, tactile sensors, human interface, and virtual reality.